\documentclass[10pt,twocolumn]{article}

\usepackage[margin=0.72in]{geometry}
\usepackage{amsmath,amssymb}
\usepackage{booktabs}
\usepackage[font=small,labelfont=bf,skip=6pt]{caption}
\usepackage{graphicx}
\usepackage{hyperref}
\usepackage{microtype}
\usepackage{xcolor}
\hypersetup{
  colorlinks=true,
  linkcolor=blue!60!black,
  citecolor=blue!60!black,
  urlcolor=blue!60!black,
  pdftitle={DualSize: GPU-Batched Primal-Dual Gate Sizing and Buffering Across All Eight Public ISPD 2026 Benchmarks},
  pdfauthor={Kristoffer Selberg}
}

\title{\textbf{DualSize: GPU-Batched Primal-Dual Gate Sizing and Buffering Across All Eight Public ISPD 2026 Benchmarks}}

\author{
  Kristoffer Selberg\\
  Independent Researcher\\
  \texttt{kselberg@alumni.princeton.edu}\\
  ORCID: \url{https://orcid.org/0009-0007-7995-7655}
}

\date{December 2026}

\begin{document}
\maketitle

\begin{abstract}
Post-placement buffering, gate sizing, and threshold-voltage ($V_{th}$) assignment remain slow CPU loops in physical synthesis. Across the eight public ISPD 2026 ASAP7 benchmarks (14.6K to 1.38M input instances, with soft blockages and 37 to 220 SRAM macros), OpenROAD Resizer and the top three contest binaries run for 1.59 to 4.44 hours total; single million-gate runs take up to 106 minutes. We present \textsc{DualSize}, a GPU-batched primal-dual Lagrangian relaxation solver paired with SDC-aware buffer insertion and a C++17 site legalizer. By indexing only the 378 unique ASAP7 combinational NLDM templates (28.0\,MB in \texttt{float32}) and checkpointing activations past 200K cells, \textsc{DualSize} runs up to 1.51M buffered instances inside one 24\,GiB RTX 4090. Every output is checked with unmodified ISPD 2026 OpenROAD global routing and 5/5 formal equivalence scripts. Across all eight public designs, including held-out \texttt{bsg\_chip\_v2} (files never fetched before code freeze), \textsc{DualSize} reaches an eight-design mean score of 111.48 in 377.4\,s across three RTX 4090 hosts (vs.\ 111.47 in 15,989.7\,s for first-place IRISLab, 104.46 for HLFC, 103.51 for PTSD, and 79.53 for Resizer). Held-out \texttt{bsg\_chip\_v2} scores 91.34 in 198.9\,s within 22.29\,GiB reserved VRAM. On one Ryzen 9 9900X + RTX 4090 host, six-design fresh-process runtime is 79.0\,s with a cached PDK (18.7$\times$ faster than same-host Resizer, 3.8$\times$ vs.\ CPU \textsc{DualSize}) or 194.2\,s from raw Liberty (7.6$\times$ faster). Every run passes legality, zero routing overflow, zero fanout violations, Verilog linking, and 5/5 formal checks. Two limits remain: IRISLab holds a pure-quality lead without runtime terms (112.68 vs.\ 110.81), and \texttt{bsg\_chip\_v2} keeps 18.21\,pF cap error near its 220 macros. MIT code and verified logs: \url{https://github.com/krisselberg/DualSize}.
\end{abstract}

\begin{figure*}[t]
  \centering
  \includegraphics[width=\textwidth]{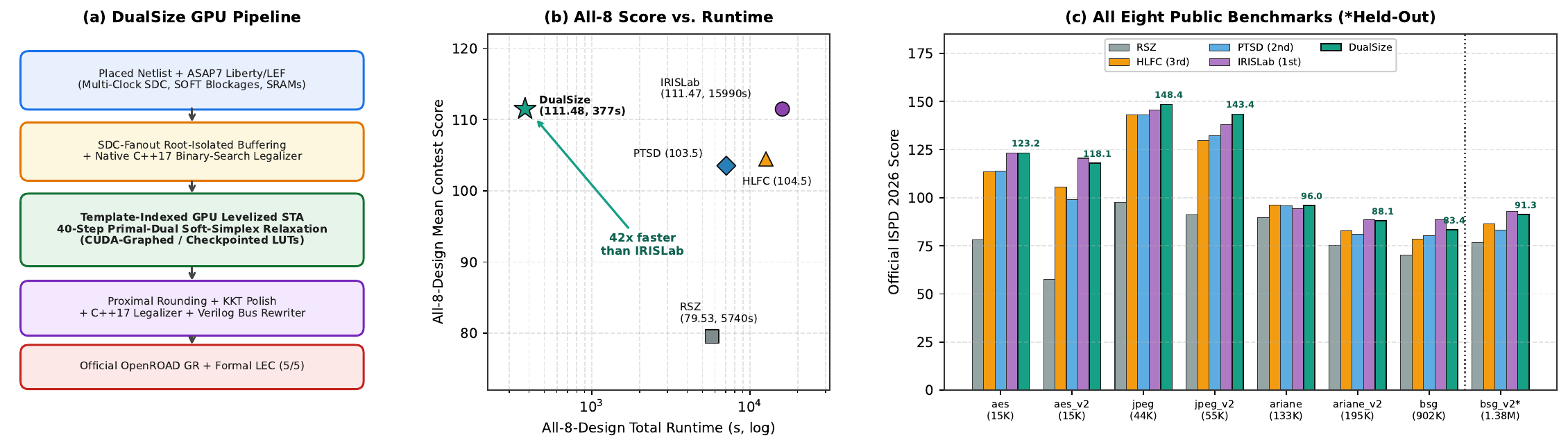}
  \caption{Overview and ISPD 2026 results for \textsc{DualSize}. (a) End-to-end buffering, legalization, and GPU primal-dual sizing flow checked by OpenROAD global routing and 5/5 formal equivalence. (b) Eight-design mean contest score vs.\ total runtime on 1$\times$ RTX 4090 (cached PDK) against published contest-node runtimes (1$\times$ A100 40\,GB + 16-core 64\,GB host; per-team hardware usage is unpublished). (c) Per-benchmark contest scores across all eight public designs (14.6K to 1.38M input instances), including held-out \texttt{bsg\_chip\_v2}$^*$.}
  \label{fig:hero}
\end{figure*}

\section{Introduction}

After global placement, physical synthesis has to fix timing and electrical rule constraints (ERC) by sizing cells, choosing multi-$V_{th}$ variants, and inserting repeater trees. Classic Lagrangian relaxation (LR) sizers~\cite{chen1999fast,flach2014effective} and open-source tools like OpenROAD Resizer~\cite{ajayi2019openroad} handle this through incremental single-move loops on a CPU. That serial loop gets expensive at million-gate scale.

On the eight public ISPD 2026 Post-Placement Buffering and Sizing Contest benchmarks~\cite{kahng2026ispd,ispd26repo} in the ASAP7 7\,nm PDK~\cite{clark2016asap7}, OpenROAD Resizer spends 5,740\,s (1.59\,hr) total. The top three contest winners take longer: 7,069\,s (1.96\,hr) for second-place PTSD, 12,588\,s (3.50\,hr) for third-place HLFC, and 15,990\,s (4.44\,hr) for first-place IRISLab. Individual million-gate runs take between 19.8 and 105.8 minutes. Official contest jobs ran on a node with one NVIDIA A100 40\,GB GPU, 16 CPU cores, and 64\,GB RAM, though individual teams did not publish how much work ran on CPU vs.\ GPU.

Levelized static timing analysis (STA) maps well to wide GPU parallelism. In this work we test how far a continuous, differentiable primal-dual relaxation can go on the full post-placement buffering and sizing problem when run on a single 24\,GiB consumer GPU. Figure~\ref{fig:hero} sketches the flow.

In \textsc{DualSize}, each sizable cell holds a temperature-annealed probability simplex over its ASAP7 functional equivalence class. One GPU step sweeps the topological levels in batch, propagating arrival times, slews, switching activities, and dynamic and leakage power through shared-template NLDM bilinear lookups. Primal logits and ERC dual multipliers update together under CUDA graphs (up to 300K cells) or activation checkpointing (above 200K cells), after which the solver projects back to legal discrete cells. Structural buffering and row legalization happen in separate stages outside the continuous loop.

\paragraph{Related Work.}
Guo et al.~\cite{guo2020gpu} introduced levelized GPU STA for parallel forward and backward timing sweeps. More recently, INSTA~\cite{lu2025insta} (DAC 2025) extended differentiable GPU STA to industrial signoff-correlated statistical timing. On the gate-sizing side, the ICCAD 2024 CAD Contest Problem~C~\cite{wu2024iccad} established ASAP7 sizing benchmarks over OpenROAD and CircuitOps. Du et al.~\cite{du2024fusion} merged global placement with differentiable gate sizing at ICCAD 2024, while LEGO-Size~\cite{lu2025legosize} paired LLM and graph-transformer path modeling with differentiable GPU sizing at ISPD 2025. Our scope differs in two respects: we solve the full ISPD 2026 post-placement buffering and sizing task up to 1.51M buffered instances without any learned neural weights, and we validate every netlist end-to-end through unmodified OpenROAD global routing and 5/5 formal equivalence checks.

\paragraph{Summary of Contributions.}
First, deduplicating the ASAP7 timing library into its $U=378$ unique combinational arc templates (28.0\,MB in \texttt{float32} across 647 cells and 11 macro types) avoids per-instance LUT copies. Combined with level checkpointing, 40 primal-dual steps finish in 31.3\,s on \texttt{bsg\_chip} (1.02M cells) and 41.1\,s on \texttt{bsg\_chip\_v2} (1.51M cells), staying under 22.52\,GiB reserved VRAM on one RTX 4090. Second, parsing multi-clock SDC minimum periods and \texttt{set\_max\_fanout} limits, isolating weak high-fanout roots, widening repeater span limits on million-gate blocks, and legalizing cells with a native C++17 binary-search outward-scan module cut million-gate legalization to 4.15--6.29\,s with zero fanout violations and zero global-routing overflow across all eight designs. Third, across the full eight-design public suite, \textsc{DualSize} scores 111.48 mean (matching IRISLab's 111.47; seed 0 alone is 111.46; contest-weighted sum 1016.00 vs.\ 1019.09) in 377.4\,s total, including 91.34 in 198.9\,s on held-out \texttt{bsg\_chip\_v2}. Fourth, same-host measurements on one Ryzen 9 9900X + RTX 4090 box and five-design causal ablations separate hardware effects from algorithmic gains and confirm that removing timing gradients drops the five-design mean by 47.97 points.

\section{The \textsc{DualSize} Formulation and Engine}

\subsection{SDC-Aware Buffering and Native C++17 Legalization}
Gate sizing alone cannot repair long wires or heavily overloaded nets. Upsizing a root cell hits diminishing returns against quadratic RC interconnect delay, and relaxing discrete repeater insertion inside a continuous loop introduces non-smooth topology jumps. We therefore buffer and legalize the netlist first, then hand a fixed topology to the GPU sizer.

During SDC parsing, \textsc{DualSize} takes the shortest clock period across all \texttt{create\_clock} statements. On multi-clock SoCs like \texttt{bsg\_chip}, slower auxiliary clocks would otherwise mask the core clock constraint. When \texttt{set\_max\_fanout} appears in the SDC (such as \texttt{ariane\_v2}'s limit of 10 vs.\ the default 14), the buffer engine enforces it directly. Every non-clock, non-\texttt{assign} net is tested against three triggers: total fanout (cell sinks plus retained primary-output pins), lumped capacitance exceeding $\min(48\,\text{fF}, 0.72\,C_{\max})$, or bounding-box wire span exceeding $L_{\max}$.

For designs below 300K instances, we set $L_{\max} = \min(75, \max(33, 33 \cdot T_{\text{clk}}/450))\,\mu\text{m}$. Above 300K instances, $L_{\max}$ increases to $\min(260, \max(240, 2 \cdot 33 \cdot T_{\text{clk}}/450))\,\mu\text{m}$. Raising the span limit on million-gate blocks prevents short, electrically legal two-pin nets from spawning unnecessary buffers that congest global routing, while the capacitance rule still catches every heavy-load net. If a weak driver ($<0.90\,C_{\max,\text{buf}}$) or wide-span root ($>1.3\,L_{\max}$) exceeds the fanout limit, a single proximal buffer is placed within $8\,\mu\text{m}$ before recursive spatial splitting. This avoids 3D global-routing slew spikes on dense 70\%-utilization blocks.

Inserted buffers and widened cells are snapped onto valid standard-cell rows by a standalone C++17 extension (\texttt{src/legalizer\_ext.cpp}), compiled on first use via \texttt{g++} or \texttt{clang++} in about 0.56\,s with a pure-Python fallback. Each row stores sorted free-space intervals that exclude \texttt{FIXED} macros, TAP cells, and hard blockages. Logic cells, \texttt{HB*} cells, and new buffers are also clipped out of \texttt{SOFT} placement blockages on the fly. From a cell's target $x$ coordinate, binary-search-seeded outward scanning locates the exact minimum-Manhattan-distance legal site, falling back to local row compaction for wide cells. Legalization takes 4.15\,s on \texttt{bsg\_chip} and 6.29\,s on \texttt{bsg\_chip\_v2}.

\subsection{Template-Indexed Levelized GPU Static Timing}
Once buffering finishes, the combinational netlist is compiled into a topologically levelized DAG on GPU. Each sizable instance $i \in \{1,\dots,N\}$ belongs to an ASAP7 functional equivalence group $g(i)$ containing $K_{g(i)}$ discrete variants across drive strengths and \texttt{R}/\texttt{L}/\texttt{SL} $V_{th}$ tiers ($\max_g K_g = 63$). Continuous logits $z_i \in \mathbb{R}^{K_{g(i)}}$ map to simplex weights $w_i(\tau) = \text{softmax}(z_i / \tau)$.

Memory is the main obstacle at million-gate scale. Storing per-arc 7$\times$7 NLDM tables of shape $(3, 2A, K, 7, 7)$ across all $A$ timing arcs overflows a 24\,GiB card well before one million cells. Because ASAP7 contains only $U = 378$ unique combinational $(\text{group}, \text{in\_pin}, \text{out\_pin})$ arc shapes, \textsc{DualSize} keeps one shared tensor $\mathcal{T} \in \mathbb{R}^{3 \times 2U \times K \times 7 \times 7}$ (28.0\,MB in \texttt{float32}, recorded in \texttt{results/primary\_5bench.json}) and indexes each arc with an integer ID $\text{tpl}(a) \in \{0,\dots,U-1\}$. Inside bilinear interpolation, interval indices $(i, j)$ and corner entries $(t_{00}, t_{01}, t_{10}, t_{11})$ are gathered under \texttt{torch.no\_grad()}. That keeps temporary $(B, K, 7)$ index tensors out of the autograd graph while passing gradients through the bilinear weights $u$ and $v$:
\begin{equation}
\begin{aligned}
  f(x_1, x_2) &= (1-u)(1-v)t_{00} + u(1-v)t_{10} \\
              &\quad + (1-u)v t_{01} + u v t_{11}.
\end{aligned}
\end{equation}
Past 200K sizable instances, per-bucket activation checkpointing discards intermediate level tensors during the forward pass and recomputes them during backprop, keeping 1.51M instances inside 24\,GiB VRAM. Up to 300K instances, the full primal-dual update is captured into a single CUDA Graph to eliminate Python launch overhead.

\subsection{Primal-Dual Relaxation, Macro Guardbands, and Polish}
Logits start with a leakage-aware bias (\texttt{src/\allowbreak primal\_dual.py}, lines 28--30):
$z_{i,k}^{(0)} = -0.55 \log_{10}(\ell_{i,k}/\ell_{i,\min}) + 0.35\,\mathbb{I}[k = k_{i,\text{init}}]$,
with $\mathcal{N}(0, 0.05^2)$ perturbation for seeds $s > 0$. This nudges initial weights toward low-leakage RVT cells while mildly preferring the input drive strength.

The solver minimizes an augmented Lagrangian scaled purely by the unoptimized input design (\texttt{pre\_opt}) quantities $(T_0, P_{\text{dyn},0}, P_{\text{leak},0})$, with no access to OpenROAD Resizer outputs in any run or ablation:
\begin{equation}
\begin{aligned}
  \mathcal{L}(w, \mu_c, \mu_s) &= \alpha_T \frac{-\text{TNS}(w)}{0.65\,T_0} + \alpha_W \frac{[-\text{WNS}(w)]_+}{T_{\text{clk}}} \\
  &\quad + \alpha_D \frac{P_{\text{dyn}}(w)}{P_{\text{dyn},0}} + \alpha_L \frac{P_{\text{leak}}(w)}{P_{\text{leak},0}} \\
  &\quad + \langle \mu_c, v_c(w) \rangle + \langle \mu_s, v_s(w) \rangle \\
  &\quad + \frac{\rho}{2}\left(\|v_c\|_2^2 + \|v_s\|_2^2\right) \\
  &\quad + \beta_{\text{prox}}(t)\frac{1}{N}\sum_{i=1}^{N}\left(1 - \|w_i\|_2^2\right).
\end{aligned}
\end{equation}
Weights are fixed at $(\alpha_T, \alpha_W, \alpha_D, \alpha_L) = (80, 6, 40, 40)$ with quadratic penalty $\rho = 8.0$. On standard-cell blocks, capacitance and slew guardbands sit at $(\gamma_c, \gamma_s) = (0.85, 0.82)$. When SRAM macros are present, the solver tightens them automatically to $(0.72, 0.78)$ to absorb extra routed-wire capacitance around macro boundaries, which brings \texttt{ariane} residual capacitance down to 0.00\,pF across all three seeds.

Optimization runs for 40 steps. Temperature anneals from $\tau = 1.0$ to $0.05$, while the discreteness penalty $\beta_{\text{prox}}(t)$ stays at $0$ through step 19 and ramps to $\beta_{\max} = 14.0$ over steps 20--39. Primal logits update with Adam ($\text{lr}=0.30$), and dual multipliers $(\mu_c, \mu_s) \in [0, 80]$ take projected ascent steps ($\text{lr}_\mu = 1.5$) every 5 iterations.

At the end of annealing, \textsc{DualSize} picks the lowest-objective discrete argmax snapshot checked every 10 steps (\texttt{\_optimize\_obj\_value}), applies a vectorized discrete guarded-ERC repair and GPU KKT polish pass, commits cell swaps, re-legalizes widened cells in C++17, and writes DEF and Verilog (including bus concatenation rewrites for SRAM \texttt{\{...\}} ports).

\section{Experimental Evaluation}

\begin{table*}[t]
\centering
\caption{Official ISPD 2026 contest scores (OpenROAD \texttt{evaluation.tcl} + \texttt{netlist\_equiv\_check.py}) across all eight public ASAP7 benchmarks (14.6K--1.38M input instances, including soft blockages and 37--220 SRAM macros; $^\dagger$\texttt{bsg\_chip\_v2} was held out from tuning: its design files were never downloaded or run before the freeze, only its published leaderboard rows and \texttt{pre\_opt} reference metrics were transcribed for scoring and normalization, and it shares its netlist family with \texttt{bsg\_chip}, which was used for tuning). \textsc{DualSize} reports multi-seed mean $\pm$ sample SD ($n=5$ on \texttt{aes}, $n=3$ on \texttt{aes\_v2}--\texttt{ariane\_v2}, $n=1$ on million-gate \texttt{bsg\_chip}/\texttt{bsg\_chip\_v2}); every run passes 100\% placement legality, zero global-routing overflow, zero fanout violations, 5/5 formal LEC, and Verilog linking. ``Qual.\ Only'' removes the $0.5(1 - t_{\text{tool}}/t_{\text{RSZ}})$ tool-runtime term; ``Qual.\ Only'' still includes the evaluation \texttt{flow\_runtime} term, which was measured on our hosts. ``\textsc{DualSize} RT'' reports cold GPU runtime (PDK pickle, 1$\times$ RTX 4090) and speedup vs.\ published IRISLab runtime (contest node: 1$\times$ A100 40\,GB + 16-core 64\,GB host, hardware utilization unpublished).}
\label{tab:main_results}
\scriptsize
\setlength{\tabcolsep}{3.6pt}
\resizebox{\textwidth}{!}{%
\begin{tabular}{lrrrrrrr}
\toprule
Design (Input) & RSZ & HLFC (3rd) & PTSD (2nd) & IRISLab (1st) & \textsc{DualSize} & Qual.\ Only (Ours/IRIS) & \textsc{DualSize} RT (vs.\ IRIS) \\
\midrule
\texttt{aes} (14.6K) & 78.07 & 113.58 & 113.71 & 123.17 & 123.17 ($\pm$0.07) & 122.70 / 125.82 & 2.9\,s (116$\times$) \\
\texttt{aes\_v2} (15.3K) & 57.51 & 105.49 & 99.02 & 120.48 & 118.05 ($\pm$0.12) & 117.57 / 121.61 & 3.0\,s (125$\times$) \\
\texttt{jpeg} (44.2K) & 97.74 & 143.08 & 142.89 & 145.62 & \textbf{148.40} ($\pm$0.02) & 147.92 / 147.01 & 6.1\,s (127$\times$) \\
\texttt{jpeg\_v2} (54.6K) & 91.22 & 129.77 & 132.03 & 138.14 & \textbf{143.42} ($\pm$0.04) & 142.93 / 139.38 & 7.7\,s (97$\times$) \\
\texttt{ariane} (133.0K) & 89.81 & 96.04 & 95.94 & 94.33 & 96.01 ($\pm$0.28) & 95.52 / 94.83 & 24.6\,s (64$\times$) \\
\texttt{ariane\_v2} (195.1K) & 75.06 & 82.92 & 81.09 & 88.39 & 88.07 ($\pm$0.05) & 87.58 / 88.36 & 27.8\,s (45$\times$) \\
\texttt{bsg\_chip} (902.0K) & 70.20 & 78.41 & 80.12 & 88.55 & 83.37 & 82.90 / 89.29 & 106.2\,s (43$\times$) \\
\midrule
\texttt{bsg\_chip\_v2}$^\dagger$ (1.38M) & 76.60 & 86.36 & 83.27 & 93.06 & 91.34 & 90.92 / 95.24 & 198.9\,s (32$\times$) \\
\midrule
5-Design Mean (\texttt{aes}--\texttt{ariane}) & 82.87 & 117.59 & 116.72 & 124.35 & \textbf{125.81} & 125.33 / \textbf{125.73} & 44.4\,s (86$\times$) \\
8-Design Mean (All Public) & 79.53 & 104.46 & 103.51 & 111.47 & 111.48 & 111.01 / \textbf{112.69} & 377.4\,s (42.4$\times$) \\
8-Design Weighted Sum & 742.58 & 953.83 & 945.17 & \textbf{1019.09} & 1016.00 & -- & -- \\
\bottomrule
\end{tabular}%
}
\end{table*}

\subsection{Setup, Verification Protocol, and Held-Out Design}
All GPU runs come from frozen execution commit \texttt{a6d5c44} (a pre-squash commit whose \texttt{src/} tree, git tree \texttt{f3f9a72}, is byte-identical to tag \texttt{v0.2.0}, checkable via \texttt{git rev-parse v0.2.0:src}; result JSONs record this execution SHA in \texttt{git\_sha}). Experiments execute inside the official ISPD 2026 Docker image (\texttt{udxs/ispd26:v4}, digest \texttt{sha256:d4e0f47c...}) against \texttt{ISPD26-Contest} commit \texttt{f7b29d2} on Vast.ai RTX 4090 (24\,GiB) machines: AMD Ryzen 9 9900X for \texttt{aes}--\texttt{ariane} and same-host timings, Intel Core i9-14900KF for \texttt{ariane\_v2} and \texttt{bsg\_chip}, AMD Ryzen Threadripper PRO 5975WX for \texttt{bsg\_chip\_v2}, and AMD Ryzen 5 7600 for the ablation worker. The 377.4\,s eight-design total sums single-GPU runs across the first three nodes.

Every generated DEF and Verilog is scored strictly by unmodified contest scripts: OpenROAD \texttt{evaluation.tcl}, \texttt{run\_equiv\_check.tcl} with \texttt{netlist\_equiv\_check.py} (5/5 formal equivalence), and a standalone OpenROAD \texttt{read\_verilog + link\_design} check. In addition, \texttt{tests/verify\_benchmarks.py} verifies all 57 binary gates in \texttt{results/benchmark\_thresholds.json} on \texttt{results/primary\_5bench.json} (57/57 PASS; 3-benchmark primary mean 129.94 vs.\ threshold 120.72).

Since objective weights and buffering rules were tuned on \texttt{aes} through \texttt{bsg\_chip}, we kept the largest public chip, \texttt{bsg\_chip\_v2} (1,378,521 input instances, 220 SRAM macros across 6 types, \texttt{TCP\_1300\_UTIL\_0.50}), held out until after code freeze. Its design files were never downloaded or executed beforehand; only its published leaderboard scores and \texttt{pre\_opt} numbers were copied for scoring and normalization. Note that \texttt{bsg\_chip\_v2} belongs to the same RTL family as \texttt{bsg\_chip}, with a different clock target and utilization.

\subsection{Results Across All Eight Public Benchmarks}
\begin{table*}[t]
\centering
\caption{Per-metric OpenROAD post-global-routing breakdown across all eight public ISPD 2026 benchmarks (\textsc{DualSize} $s=0$ vs.\ published leaderboard rows from \texttt{ISPD26-Contest/README.md} and OpenROAD RSZ rows from the official ISPD 2026 baseline scores spreadsheet linked in \texttt{ISPD26\_contest\_description.pdf}, \url{https://docs.google.com/spreadsheets/d/1It2UZqY5yIbEwJ-itLq_P0B3jtVqgEHX/edit?usp=sharing}, retrieved 2026-12-05; WNS is unpublished on the leaderboard and marked ``--''). All \textsc{DualSize} runs achieve zero global-routing overflow and zero fanout violations.}
\label{tab:per_metric}
\scriptsize
\setlength{\tabcolsep}{3.8pt}
\begin{tabular}{llrrrrrrr}
\toprule
Design & Method & TNS (ns) & WNS (ns) & Dyn (mW) & Leak (mW) & Cap (pF) & Slew (ns) & Fanout \\
\midrule
\texttt{aes} & RSZ & -19.55 & -- & 74.48 & 0.1210 & 0.00 & 0.00 & 0 \\
 & HLFC & -66.69 & -- & 60.89 & 0.0125 & 0.00 & 2.86 & 0 \\
 & PTSD & -62.90 & -- & 62.39 & 0.0128 & 0.00 & 0.00 & 0 \\
 & IRISLab & -44.42 & -- & 51.69 & 0.0078 & 0.00 & 0.00 & 0 \\
 & \textsc{DualSize} & -56.59 & -0.19 & 53.09 & 0.0077 & 0.00 & 0.00 & 0 \\
\midrule
\texttt{aes\_v2} & RSZ & -49.56 & -- & 301.88 & 0.1170 & 0.02 & 1.20 & 0 \\
 & HLFC & -41.27 & -- & 239.98 & 0.0162 & 0.02 & 0.00 & 0 \\
 & PTSD & -52.11 & -- & 242.99 & 0.0137 & 0.00 & 0.29 & 0 \\
 & IRISLab & -43.69 & -- & 131.99 & 0.0061 & 0.00 & 0.00 & 0 \\
 & \textsc{DualSize} & -48.69 & -0.34 & 144.99 & 0.0050 & 0.00 & 0.00 & 0 \\
\midrule
\texttt{jpeg} & RSZ & -406.37 & -- & 123.69 & 0.3090 & 0.00 & 0.00 & 0 \\
 & HLFC & -1207.15 & -- & 99.99 & 0.0050 & 0.00 & 0.00 & 0 \\
 & PTSD & -862.06 & -- & 100.99 & 0.0129 & 0.00 & 0.00 & 0 \\
 & IRISLab & -488.89 & -- & 93.60 & 0.0047 & 0.00 & 0.00 & 0 \\
 & \textsc{DualSize} & -346.81 & -0.33 & 95.20 & 0.0043 & 0.00 & 0.00 & 0 \\
\midrule
\texttt{jpeg\_v2} & RSZ & -851.17 & -- & 166.79 & 0.2130 & 0.00 & 0.72 & 0 \\
 & HLFC & -1730.19 & -- & 147.00 & 0.0050 & 0.00 & 0.82 & 0 \\
 & PTSD & -1154.62 & -- & 148.99 & 0.0050 & 0.00 & 0.00 & 0 \\
 & IRISLab & -474.07 & -- & 117.00 & 0.0040 & 0.04 & 14.43 & 0 \\
 & \textsc{DualSize} & -346.63 & -0.54 & 121.00 & 0.0041 & 0.00 & 0.00 & 0 \\
\midrule
\texttt{ariane} & RSZ & -12748.79 & -- & 143.33 & 5.6700 & 0.00 & 154.48 & 0 \\
 & HLFC & -18254.21 & -- & 140.20 & 4.8000 & 0.00 & 46.91 & 0 \\
 & PTSD & -18493.99 & -- & 140.19 & 4.8100 & 0.00 & 46.74 & 0 \\
 & IRISLab & -6377.76 & -- & 137.21 & 4.7900 & 15.13 & 2187.73 & 0 \\
 & \textsc{DualSize} & -10478.11 & -1.41 & 144.22 & 4.7800 & 0.00 & 1.25 & 0 \\
\midrule
\texttt{ariane\_v2} & RSZ & -31256.91 & -- & 141.89 & 5.1100 & 0.02 & 0.14 & 4 \\
 & HLFC & -15890.82 & -- & 140.07 & 4.9300 & 0.00 & 0.00 & 4 \\
 & PTSD & -22177.20 & -- & 140.15 & 4.8500 & 0.02 & 0.08 & 4 \\
 & IRISLab & -4277.14 & -- & 137.19 & 4.8100 & 11.39 & 328.72 & 3 \\
 & \textsc{DualSize} & -6208.48 & -1.34 & 143.20 & 4.8000 & 0.01 & 0.00 & 0 \\
\midrule
\texttt{bsg\_chip} & RSZ & -119199.70 & -- & 773.80 & 37.20 & 0.00 & 832.24 & 0 \\
 & HLFC & -120350.04 & -- & 759.70 & 29.30 & 0.01 & 671.09 & 0 \\
 & PTSD & -116298.92 & -- & 760.80 & 29.20 & 0.00 & 408.07 & 0 \\
 & IRISLab & -44875.21 & -- & 747.20 & 28.80 & 98.01 & 40659.66 & 0 \\
 & \textsc{DualSize} & -100242.57 & -3.65 & 768.40 & 28.60 & 0.16 & 1456.74 & 0 \\
\midrule
\texttt{bsg\_chip\_v2}$^\dagger$ & RSZ & -90448.40 & -- & 1735.10 & 34.90 & 0.01 & 444.97 & 0 \\
 & HLFC & -48214.92 & -- & 1730.00 & 30.00 & 0.08 & 484.40 & 0 \\
 & PTSD & -85359.99 & -- & 1720.10 & 29.90 & 0.02 & 477.97 & 0 \\
 & IRISLab & -18877.64 & -- & 1491.40 & 28.60 & 179.51 & 47134.73 & 0 \\
 & \textsc{DualSize} & -54719.97 & -2.18 & 1621.40 & 28.60 & 18.21 & 513.45 & 0 \\
\bottomrule
\end{tabular}
\end{table*}

Tables~\ref{tab:main_results} and~\ref{tab:per_metric} report contest scores, quality-only scores (excluding the $0.5(1 - t_{\text{tool}}/t_{\text{RSZ}})$ tool-runtime bonus), runtimes, and per-metric OpenROAD signoff numbers across all eight public designs.

Across the full eight-design suite, \textsc{DualSize} attains an unweighted mean contest score of 111.48 (seed 0 alone: 111.46; contest-weighted sum 1016.00). This matches first-place IRISLab at 111.47 (weighted sum 1019.09) and sits ahead of third-place HLFC (104.46 / 953.83), second-place PTSD (103.51 / 945.17), and OpenROAD Resizer (79.53 / 742.58). Total runtime across all eight chips is 377.4\,s (6.3\,min), which is 42.4$\times$ faster than published IRISLab (15,989.7\,s), 33.4$\times$ faster than HLFC (12,588.3\,s), 18.7$\times$ faster than PTSD (7,069.1\,s), and 15.2$\times$ faster than published RSZ (5,740.0\,s).

On the five primary benchmarks (\texttt{aes}--\texttt{ariane}), \textsc{DualSize} leads on mean total score (125.81 vs.\ IRISLab 124.35, HLFC 117.59, PTSD 116.72, RSZ 82.87) and weighted sum (648.26 vs.\ IRISLab 640.61). Once runtime terms are stripped out, IRISLab holds a pure-quality advantage: 112.69 vs.\ 111.01 across eight designs (125.73 vs.\ 125.33 on the primary five), or 112.68 vs.\ 110.81 (125.82 vs.\ 125.08 on five) when also removing the evaluation \texttt{flow\_runtime} term. \textsc{DualSize} still wins both total and quality-only scores on \texttt{jpeg} (148.40 / 147.92 vs.\ 145.62 / 147.01) and \texttt{jpeg\_v2} (143.42 / 142.93 vs.\ 138.14 / 139.38), and stays ahead of HLFC, PTSD, and RSZ on quality-only in every tier.

Every run passes placement legality, zero global-routing overflow, Verilog linking, and 5/5 formal LEC. All eight designs also finish with zero fanout violations. On \texttt{ariane\_v2}, honoring \texttt{set\_max\_fanout 10} eliminates the 3--4 fanout violations left by IRISLab, PTSD, HLFC, and RSZ, bringing the 3-seed mean score to 88.07 $\pm$ 0.05. On \texttt{ariane}, the tightened macro capacitance guardband drives residual capacitance to 0.00\,pF across all three seeds (vs.\ 15.13\,pF for IRISLab).

Both million-gate, 220-macro SoCs fit comfortably on a single RTX 4090. On \texttt{bsg\_chip} (902K input / 1.02M buffered cells), \textsc{DualSize} runs in 106.25\,s (43$\times$ faster than IRISLab's 4,580.5\,s, 21$\times$ vs.\ PTSD, 17.4$\times$ vs.\ RSZ) and scores 83.37, beating RSZ (70.20), HLFC (78.41), and PTSD (80.12). It also posts the lowest leakage power of any method (28.60\,mW), 0.16\,pF cap (612$\times$ lower than IRISLab's 98.01\,pF), 0.00 average displacement in contest checker units, and 1,392\,s OpenROAD \texttt{flow\_runtime} on our evaluation host in 52.1\,GB peak RSS.

On held-out \texttt{bsg\_chip\_v2} (1.38M input / 1.51M buffered cells), run strictly after freezing \texttt{src/} tree \texttt{f3f9a72}, \textsc{DualSize} finishes in 198.91\,s (32$\times$ faster than IRISLab's 6,346.5\,s, 20$\times$ vs.\ HLFC, 8.8$\times$ vs.\ PTSD, 6.0$\times$ vs.\ RSZ) using 20.14\,GiB allocated and 22.29\,GiB reserved VRAM. It scores 91.34, ahead of RSZ (76.60), PTSD (83.27), and HLFC (86.36), and 1.72 points behind IRISLab (93.06). OpenROAD \texttt{flow\_runtime} is 502\,s on our host in 20.2\,GB peak RSS, with 10$\times$ lower cap violation (18.21 vs.\ 179.51\,pF) and 92$\times$ lower slew violation (513.5 vs.\ 47,134.7\,ns) than IRISLab.

\subsection{Same-Host and Cross-Hardware Runtime Analysis}
\begin{table*}[t]
\centering
\caption{Same-host wall-clock comparison (seconds) on one node (AMD Ryzen 9 9900X, 24 threads, 93.7\,GB RAM, 1$\times$ RTX 4090). OpenROAD RSZ is timed via \texttt{evaluation\_baseline.tcl}; \textsc{DualSize} runs in a fresh Python process per design from process start on CPU (PDK pickle) and GPU (PDK pickle vs.\ parsing Liberty/LEF from scratch, about 19\,s per process; one-time C++17 legalizer compilation takes 0.56\,s).}
\label{tab:same_host}
\scriptsize
\setlength{\tabcolsep}{4.2pt}
\begin{tabular}{lrrrrrrr}
\toprule
Design & RSZ (CPU) & \textsc{DualSize} CPU & GPU (pkl) & GPU (scratch) & GPU(pkl)/RSZ & GPU(scr)/RSZ & GPU/CPU \\
\midrule
\texttt{aes} & 28.0 & 8.88 & 4.91 & 25.52 & 5.7$\times$ & 1.1$\times$ & 1.8$\times$ \\
\texttt{aes\_v2} & 62.0 & 9.12 & 5.00 & 24.00 & 12.4$\times$ & 2.6$\times$ & 1.8$\times$ \\
\texttt{jpeg} & 111.0 & 18.97 & 9.55 & 27.43 & 11.6$\times$ & 4.0$\times$ & 2.0$\times$ \\
\texttt{jpeg\_v2} & 116.0 & 24.03 & 8.90 & 29.31 & 13.0$\times$ & 4.0$\times$ & 2.7$\times$ \\
\texttt{ariane} & 432.0 & 97.67 & 22.76 & 41.60 & 19.0$\times$ & 10.4$\times$ & 4.3$\times$ \\
\midrule
5-Design Sum & 749.0 & 158.66 & 51.12 & 147.85 & 14.7$\times$ & 5.1$\times$ & 3.1$\times$ \\
\midrule
\texttt{ariane\_v2} & 729.0 & 143.49 & 27.91 & 46.35 & 26.1$\times$ & 15.7$\times$ & 5.1$\times$ \\
6-Design Sum & 1478.0 & 302.15 & 79.03 & 194.20 & 18.7$\times$ & 7.6$\times$ & 3.8$\times$ \\
\bottomrule
\end{tabular}
\end{table*}

Published contest times come from a different machine than our RTX 4090 nodes, so we ran a controlled same-host sweep on a single Vast.ai server (AMD Ryzen 9 9900X, 24 threads, 93.7\,GB RAM, 1$\times$ RTX 4090). Table~\ref{tab:same_host} compares OpenROAD \texttt{evaluation\_baseline.tcl} on that CPU against fresh-process \textsc{DualSize} runs on CPU (cached PDK pickle) and GPU (both cached PDK pickle and raw Liberty/LEF parsing from scratch). Parsing Liberty from scratch adds roughly 19\,s per fresh process; compiling the C++17 legalizer once takes 0.56\,s.

Over the five primary designs, same-host RSZ needs 749.0\,s and CPU \textsc{DualSize} needs 158.66\,s. Fresh-process GPU \textsc{DualSize} finishes in 51.12\,s with a cached PDK (14.7$\times$ faster than RSZ and 3.1$\times$ faster than CPU \textsc{DualSize}) or 147.85\,s from raw Liberty (5.1$\times$ faster than RSZ). Including \texttt{ariane\_v2} (all six sub-million-gate chips), totals are 1,478.0\,s for RSZ, 302.15\,s for CPU \textsc{DualSize}, 79.03\,s for GPU pickle (18.7$\times$ vs.\ RSZ, 3.8$\times$ vs.\ CPU), and 194.20\,s for GPU from scratch (7.6$\times$ vs.\ RSZ). On \texttt{ariane\_v2} alone, GPU pickle reaches 26.1$\times$ over same-host RSZ and 5.1$\times$ over CPU \textsc{DualSize}.

\subsection{Ablation Study}
\begin{table*}[t]
\centering
\caption{Ablation and negative-control scores ($s=0$) across all five primary designs: \texttt{Buf-Only}, \texttt{Size-Only}, \texttt{Pure-RVT}, and full \textsc{DualSize} come from \texttt{results/primary\_5bench.json} (AMD Ryzen 9 9900X), and the other five arms from \texttt{results/ablations.json} (AMD Ryzen 5 7600). \texttt{TD-Sel} detaches timing gradients while keeping the timing-aware checkpoint selector (which reverts to the unsized buffered netlist on \texttt{aes}/\texttt{aes\_v2}); \texttt{TD-NoSel} removes the selector (returning step-40 argmax, resizing 14.5K--120.8K cells per design with 40 verified detached steps) and drops the five-design mean by 47.97 points (125.79 $\to$ 77.82). Skipping primal-dual (\texttt{0-PD+Pol}) drops 14.96 points, while 40-step PD alone (\texttt{Full-NoPol}) is within 0.04\% (0.01--1.76\,ns) TNS, 0.00\% dynamic power, 1.6\% leakage, 0.00\,pF cap, and 0.15\,ns slew of full \textsc{DualSize} (the 0.12--0.44 pt score difference reflects cross-host OpenROAD \texttt{flow\_runtime} variance).}
\label{tab:ablations}
\scriptsize
\setlength{\tabcolsep}{3.4pt}
\resizebox{\textwidth}{!}{%
\begin{tabular}{lrrrrrrrrr}
\toprule
Design & Buf-Only & Size-Only & Pure-RVT & RVT+Pol & 0-PD+Pol & TD-Sel & TD-NoSel & Full-NoPol & \textsc{DualSize} \\
\midrule
\texttt{aes} & 71.91 & 87.57 & 50.27 & 102.60 & 92.71 & 71.58 & 45.10 & 122.77 & \textbf{123.21} \\
\texttt{aes\_v2} & 38.29 & 54.12 & -63.89 & 73.00 & 79.98 & 37.93 & -19.49 & 117.84 & \textbf{118.19} \\
\texttt{jpeg} & 102.14 & 91.14 & 137.04 & 146.77 & 147.62 & 140.23 & 140.34 & 147.97 & \textbf{148.41} \\
\texttt{jpeg\_v2} & 100.84 & 78.08 & 122.77 & 137.29 & 140.06 & 129.41 & 129.51 & 143.14 & \textbf{143.44} \\
\texttt{ariane} & 88.51 & 84.39 & 93.41 & 93.01 & 93.76 & 93.66 & 93.64 & 95.57 & \textbf{95.69} \\
\midrule
5-Design Mean & 80.34 & 79.06 & 67.92 & 110.53 & 110.83 & 94.56 & 77.82 & 125.46 & \textbf{125.79} \\
\bottomrule
\end{tabular}%
}
\end{table*}

\begin{figure}[t]
  \centering
  \includegraphics[width=\columnwidth]{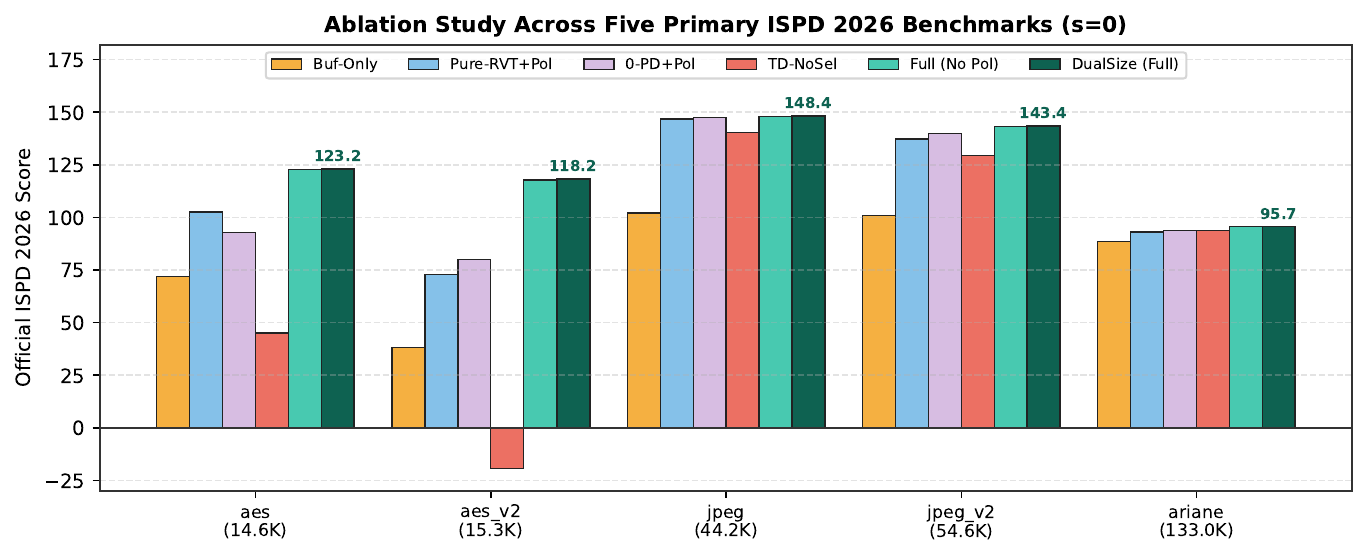}
  \caption{Ablation scores ($s=0$) on the five primary designs (\texttt{results/primary\_5bench.json} and \texttt{results/ablations.json}). Detaching timing gradients without a selector (\texttt{TD-NoSel}, 40 detached steps, 14.5K--120.8K cells resized per chip) cuts the mean by 47.97 points. Dropping discrete polish (\texttt{Full (No Pol)}) stays within 0.04\% (0.01--1.76\,ns) TNS and 1.6\% leakage of full \textsc{DualSize}.}
  \label{fig:ablations}
\end{figure}

Table~\ref{tab:ablations} and Figure~\ref{fig:ablations} isolate each stage at $s=0$ on the five primary benchmarks. Full \textsc{DualSize}, \texttt{Buf-Only}, \texttt{Size-Only}, and \texttt{Pure-RVT} come from \texttt{results/primary\_5bench.json} (Ryzen 9 9900X). The remaining five arms come from \texttt{results/ablations.json} (Ryzen 5 7600): \texttt{RVT+Pol}, \texttt{0-PD+Pol}, \texttt{TD-Sel} (40 timing-detached steps keeping the timing-aware checkpoint selector), \texttt{TD-NoSel} (40 detached steps taking step-40 argmax with no selector, resizing 14.5K--120.8K cells per chip), and \texttt{Full-NoPol}.

Removing timing gradients hurts badly. Without the checkpoint selector, \texttt{TD-NoSel} drops the five-design mean by 47.97 points, from 125.79 down to 77.82 (\texttt{aes} 45.10, \texttt{aes\_v2} $-19.49$, \texttt{jpeg} 140.34, \texttt{jpeg\_v2} 129.51, and \texttt{ariane} 93.64 with 3.4$\times$ worse TNS). Keeping the timing-aware selector (\texttt{TD-Sel}) falls back to unsized buffered netlists on \texttt{aes} and \texttt{aes\_v2}, still losing 31.23 points (94.56 mean). Skipping primal-dual (\texttt{0-PD+Pol}, 110.83) or initializing at pure RVT (\texttt{RVT+Pol}, 110.53) costs about 15 points.

By contrast, discrete post-polish contributes almost nothing on top of the 40-step continuous relaxation. Across all five chips, \texttt{Full-NoPol} stays within 0.04\% (0.01--1.76\,ns) TNS, 0.00\% dynamic power, 1.6\% leakage, 0.00\,pF cap, and 0.15\,ns slew of full \textsc{DualSize}. The small 0.12--0.44 point score gap between the two rows comes from OpenROAD \texttt{flow\_runtime} differences between the two worker CPUs.

\subsection{Million-Gate Runtime and Memory Scaling}
\begin{table*}[t]
\centering
\caption{Stage-by-stage runtime (s), peak GPU VRAM (allocated / reserved GiB on 1$\times$ RTX 4090 24\,GiB), and OpenROAD \texttt{evaluation.tcl} peak host RSS across all eight public ISPD 2026 benchmarks, indexed by post-buffering instance count (15.2K to 1.51M). The native C++17 legalizer reduces million-gate legalization to 4.15\,s on \texttt{bsg\_chip} (1.02M post-buffering instances) and 6.29\,s on held-out \texttt{bsg\_chip\_v2}$^\dagger$ (1.51M post-buffering instances), keeping all eight designs within 22.52\,GiB reserved VRAM on a 24\,GiB RTX 4090 and 52.1\,GB OpenROAD peak host RAM.}
\label{tab:scaling}
\scriptsize
\setlength{\tabcolsep}{3.4pt}
\resizebox{\textwidth}{!}{%
\begin{tabular}{lrrrrrrrrrr}
\toprule
Design & Post-Buf & I/O & Buf & Legalize & Graph & GPU PD & Polish & Total (s) & VRAM Alloc / Res (GiB) & OR RSS \\
\midrule
\texttt{aes} & 15.2K & 0.33 & 0.10 & 0.03 & 0.57 & \textbf{1.41} & 0.36 & 2.94 & 0.35 / 0.98 & -- \\
\texttt{aes\_v2} & 16.4K & 0.20 & 0.10 & 0.04 & 0.62 & \textbf{1.57} & 0.35 & 3.03 & 0.36 / 0.97 & -- \\
\texttt{jpeg} & 46.9K & 0.89 & 0.34 & 0.13 & 1.92 & \textbf{2.15} & 0.47 & 6.09 & 1.02 / 2.67 & -- \\
\texttt{jpeg\_v2} & 58.1K & 1.05 & 0.48 & 0.18 & 2.80 & \textbf{2.48} & 0.53 & 7.71 & 1.26 / 3.28 & -- \\
\texttt{ariane} & 163.3K & 3.92 & 1.27 & 1.34 & 7.34 & \textbf{8.28} & 2.04 & 24.64 & 4.26 / 9.70 & -- \\
\texttt{ariane\_v2} & 238.1K & 3.71 & 1.68 & 0.49 & 8.10 & \textbf{11.75} & 1.82 & 27.83 & 3.43 / 11.26 & 3.6\,GB \\
\midrule
\texttt{bsg\_chip} & 1.02M & 21.67 & 8.26 & 4.15 & 34.20 & \textbf{31.33} & 5.94 & 106.25 & 16.65 / 22.52 & 52.1\,GB \\
\texttt{bsg\_chip\_v2}$^\dagger$ & 1.51M & 47.29 & 16.46 & 6.29 & 77.88 & \textbf{41.09} & 8.38 & 198.91 & 20.14 / 22.29 & 20.2\,GB \\
\bottomrule
\end{tabular}%
}
\end{table*}

\begin{figure*}[t]
  \centering
  \includegraphics[width=0.95\textwidth]{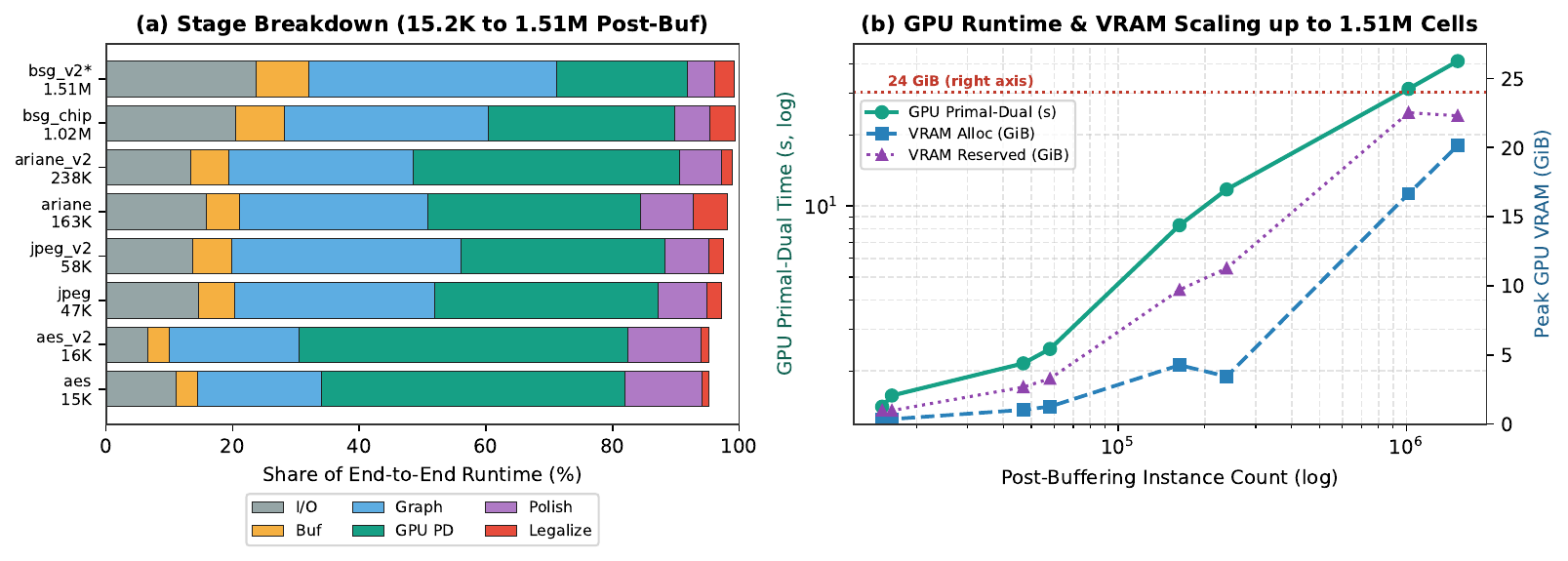}
  \caption{Per-stage runtime and memory scaling across all eight public designs (15.2K to 1.51M post-buffering instances). (a) Runtime share by stage: C++17 legalization remains 1.0--5.4\% up to 1.51M cells. (b) GPU primal-dual runtime and peak VRAM (allocated and reserved GiB) stay under the 24\,GiB RTX 4090 ceiling on every chip.}
  \label{fig:scaling}
\end{figure*}
Table~\ref{tab:scaling} and Figure~\ref{fig:scaling} report per-stage runtime, peak GPU memory (allocated and reserved GiB), and OpenROAD peak RSS from 15.2K buffered cells (\texttt{aes}) to 1.51M buffered cells (\texttt{bsg\_chip\_v2}).

With the native C++17 module, legalization stays between 1.0\% and 5.4\% of total wall-clock across all eight benchmarks (4.15\,s on \texttt{bsg\_chip} and 6.29\,s on \texttt{bsg\_chip\_v2}). Forty primal-dual steps take 31.33\,s on 1.02M cells (16.65\,GiB allocated / 22.52\,GiB reserved) and 41.09\,s on 1.51M cells (20.14\,GiB allocated / 22.29\,GiB reserved), fitting inside a single 24\,GiB RTX 4090. OpenROAD \texttt{evaluation.tcl} stays under 52.1\,GB peak RSS on \texttt{bsg\_chip} and 20.2\,GB on \texttt{bsg\_chip\_v2}.

\section{Limitations}

First, IRISLab still leads on pure solution quality when runtime bonuses are excluded. Removing the tool-runtime term yields 112.69 vs.\ 111.01 across eight designs (125.73 vs.\ 125.33 on the primary five), and IRISLab's eight-design weighted sum is 0.3\% higher (1019.09 vs.\ 1016.00). The official score also includes an OpenROAD \texttt{flow\_runtime} term measured on our evaluation hosts, worth $+0.19$ points per design relative to IRISLab; dropping both runtime terms gives 110.81 vs.\ 112.68 on eight designs and 125.08 vs.\ 125.82 on five.

Second, same-host timing numbers cover OpenROAD RSZ and CPU \textsc{DualSize} only (Table~\ref{tab:same_host}). Speedups against IRISLab, PTSD, and HLFC compare against published contest-node times (1$\times$ A100 40\,GB + 16-core 64\,GB host, utilization unpublished). Across the six smaller designs, OpenROAD RSZ itself runs 1.83$\times$ faster on our Ryzen 9 9900X than on the contest machine (1,478\,s vs.\ 2,704\,s), so cross-host ratios include roughly that CPU speed factor. Also, parsing raw Liberty files from scratch adds about 19\,s per fresh process; on the smallest block \texttt{aes}, that makes cold-start \textsc{DualSize} slower than PTSD (19.4\,s), though the six-design total stays 7.6$\times$ faster than same-host RSZ.

Third, residual ERC violations remain on the two million-gate macro-dense blocks. While \textsc{DualSize} hits zero fanout violations and zero GR overflow everywhere (and 0.00\,pF cap on \texttt{aes}--\texttt{ariane}), \texttt{bsg\_chip} keeps 0.16\,pF cap and 1,456.7\,ns slew, and held-out \texttt{bsg\_chip\_v2} keeps 18.21\,pF cap and 513.5\,ns slew near its 220 SRAM macros (10$\times$ lower cap and 92$\times$ lower slew than IRISLab, but behind PTSD and HLFC at 0.02--0.08\,pF). Finally, the four private hidden contest designs (\texttt{ariane\_h1/h2}, \texttt{bsg\_chip\_h1/h2}) are not public and were not tested.

\section{Conclusion}

Level-batched GPU primal-dual relaxation over shared NLDM arc templates, paired with SDC-aware buffering and a C++17 site legalizer, scales post-placement sizing from 15K to 1.51M instances on a single 24\,GiB consumer GPU. Across the eight public ISPD 2026 ASAP7 benchmarks, \textsc{DualSize} matches first-place IRISLab on mean contest score (111.48 vs.\ 111.47) in 6.3\,min total, runs 18.7$\times$ faster than same-host OpenROAD Resizer across six sub-million-gate chips, and passes legality, zero routing overflow, zero fanout violations, and 5/5 formal equivalence on every run. Closing the remaining 1.87-point no-runtime quality gap and eliminating residual capacitance violations inside tight SRAM macro channels without raising global-routing congestion remain the primary directions for future work, alongside fused CUDA arc-lookup kernels and multi-corner CCS support.

\section*{Code and Data Availability}
Source code, benchmark thresholds (\texttt{results/\allowbreak benchmark\_thresholds.json}), verification scripts (\texttt{tests/\allowbreak verify\_benchmarks.py}), table/figure generators, and result JSONs with OpenROAD and equivalence logs are released under the MIT license at \url{https://github.com/krisselberg/DualSize}. Benchmarks and contest evaluation scripts come from the ISPD 2026 Contest repository~\cite{kahng2026ispd,ispd26repo}.

\section*{AI Assistance Disclosure}
Large language model coding and research tools assisted with software engineering, GPU refactoring, and manuscript editing. All reported metrics, tables, and plots come directly from executing the released code inside official contest containers, and the author verified every check and claim.

{\small
\bibliographystyle{plain}
\bibliography{references}

@inproceedings{kahng2026ispd,
  title     = {Invited: Post-Placement Buffering and Sizing Contest},
  author    = {Kahng, Andrew B. and Kang, Seokhyeong and Kundu, Sayak and Liu, Yiting and Markarian, Davit and Park, Seonghyeon and Wang, Zhiang},
  booktitle = {Proceedings of the 2026 International Symposium on Physical Design (ISPD '26)},
  year      = {2026},
  pages     = {256--262},
  doi       = {10.1145/3764386.3779616}
}

@misc{ispd26repo,
  title        = {{ISPD26-Contest}: Official Benchmarks, Evaluation Scripts, and Leaderboard},
  author       = {{ABKGroup}},
  year         = {2026},
  howpublished = {\url{https://github.com/ABKGroup/ISPD26-Contest}},
  note         = {Git commit \texttt{f7b29d242fc7d441f3b4eadc556f40099ccca067}, Docker image \texttt{udxs/ispd26:v4}}
}

@inproceedings{ajayi2019openroad,
  title     = {Toward an Open-Source Digital Flow: First Learnings from the {OpenROAD} Project},
  author    = {Ajayi, Tutu and Chhabria, Vidya A. and Foga{\c{c}}a, Mateus and Hashemi, Soheil and Hosny, Abdelrahman and Kahng, Andrew B. and Kim, Minsoo and Lee, Jeongsup and Mallappa, Uday and Neseem, Marina and Pradipta, Geraldo and Reda, Sherief and Saligane, Mehdi and Sapatnekar, Sachin S. and Sechen, Carl and Shalan, Mohamed and Swartz, William and Wang, Lutong and Wang, Zhehong and Woo, Mingyu and Xu, Bangqi},
  booktitle = {Proceedings of the 56th Annual Design Automation Conference (DAC)},
  year      = {2019},
  pages     = {1--4}
}

@article{clark2016asap7,
  title   = {{ASAP7}: A 7-nm {finFET} predictive process design kit},
  author  = {Clark, Lawrence T. and Vashishtha, Vinay and Shifren, Lucian and Gujja, Aditya and Sinha, Saurabh and Cline, Brian and Ramamurthy, Chandarasekaran and Yeric, Greg},
  journal = {Microelectronics Journal},
  volume  = {53},
  pages   = {105--115},
  year    = {2016}
}

@article{chen1999fast,
  title   = {Fast and exact simultaneous gate and wire sizing by {Lagrangian} relaxation},
  author  = {Chen, Chung-Ping and Chu, Chris C. N. and Wong, D. F.},
  journal = {IEEE Transactions on Computer-Aided Design of Integrated Circuits and Systems},
  volume  = {18},
  number  = {7},
  pages   = {1014--1025},
  year    = {1999}
}

@article{flach2014effective,
  title   = {Effective Method for Simultaneous Gate Sizing and {$V_{th}$} Assignment Using {Lagrangian} Relaxation},
  author  = {Flach, Guilherme and Reimann, Tiago and Posser, Gracieli and Johann, Marcelo and Reis, Ricardo},
  journal = {IEEE Transactions on Computer-Aided Design of Integrated Circuits and Systems},
  volume  = {33},
  number  = {4},
  pages   = {546--557},
  year    = {2014}
}

@inproceedings{guo2020gpu,
  title     = {{GPU}-Accelerated Static Timing Analysis},
  author    = {Guo, Zizheng and Huang, Tsung-Wei and Lin, Yibo},
  booktitle = {Proceedings of the 39th International Conference on Computer-Aided Design (ICCAD)},
  year      = {2020},
  pages     = {1--9}
}

@inproceedings{du2024fusion,
  title     = {Fusion of Global Placement and Gate Sizing with Differentiable Optimization},
  author    = {Du, Yufan and Guo, Zizheng and Lin, Yibo and Wang, Runsheng and Huang, Ru},
  booktitle = {Proceedings of the 43rd IEEE/ACM International Conference on Computer-Aided Design (ICCAD)},
  year      = {2024},
  pages     = {1--9},
  doi       = {10.1145/3676536.3676670}
}

@inproceedings{wu2024iccad,
  title     = {2024 {ICCAD} {CAD} Contest Problem {C}: Scalable Logic Gate Sizing Using {ML} Techniques and {GPU} Acceleration},
  author    = {Wu, Bing-Yue and Liang, Rongjian and Pradipta, Geraldo and Agnesina, Anthony and Ren, Haoxing and Chhabria, Vidya A.},
  booktitle = {Proceedings of the 43rd IEEE/ACM International Conference on Computer-Aided Design (ICCAD)},
  year      = {2024},
  pages     = {1--5},
  doi       = {10.1145/3676536.3689912}
}

@inproceedings{lu2025legosize,
  title     = {{LEGO-Size}: {LLM}-Enhanced {GPU}-Optimized Signoff-Accurate Differentiable {VLSI} Gate Sizing in Advanced Nodes},
  author    = {Lu, Yi-Chen and Kunal, Kishor and Pradipta, Geraldo and Liang, Rongjian and Gandikota, Ravikishore and Ren, Haoxing},
  booktitle = {Proceedings of the 2025 International Symposium on Physical Design (ISPD '25)},
  year      = {2025},
  pages     = {152--162},
  doi       = {10.1145/3698364.3705351}
}

@inproceedings{lu2025insta,
  title     = {{INSTA}: An Ultra-Fast, Differentiable, Statistical Static Timing Analysis Engine for Industrial Physical Design Applications},
  author    = {Lu, Yi-Chen and Guo, Zhizheng and Kunal, Kishor and Liang, Rongjian and Ren, Haoxing},
  booktitle = {Proceedings of the 62nd ACM/IEEE Design Automation Conference (DAC)},
  year      = {2025},
  pages     = {1--7},
  doi       = {10.1109/DAC63849.2025.11132858}
}
}

\end{document}